\documentclass[aps,prb,twocolumn,superscriptaddress,floatfix,longbibliography,nofootinbib]{revtex4-2}
\usepackage[utf8]{inputenc}
\usepackage[T1]{fontenc}
\usepackage{lmodern}
\usepackage{amsmath,amssymb,graphicx,xcolor}
\usepackage{hyperref}
\usepackage{orcidlink}
\hypersetup{hidelinks}
\newcommand{\cfs}{CuFe$_2$S$_3$}
\newcommand{\pna}{$Pna2_1$}
\newcommand{\pcmn}{$Pcmn$}
\newcommand{\ptt}{$P2_12_12_1$}
\newcommand{\mub}{$\mu_\mathrm{B}$}
\newcommand{\G}{$\Gamma$}
\newcommand{\pnab}{1.3}
\newcommand{\pnac}{2.9}
\newcommand{\pnaspin}{0.02}
\newcommand{\pnaorb}{0.046}
\newcommand{\pnasum}{0.07}

\begin{document}
\title{Cubanite \cfs: An earth-abundant altermagnet candidate with magnetic order at room temperature}
\author{Tomas Rojas\,\orcidlink{0000-0001-5745-4255}}
\email{tomas.rojas\_s@ucr.ac.cr}
\affiliation{Sede de Occidente, Universidad de Costa Rica, San Ram\'on, Costa Rica}
\affiliation{Centro de Investigaci\'on en Ciencia e Ingenier\'ia de Materiales (CICIMA), Universidad de Costa Rica, San Jos\'e, Costa Rica}
\author{Ruhi Thorat\,\orcidlink{0009-0004-1597-004X}}
\affiliation{Department of Physics and Astronomy, Ohio University, Athens, Ohio 45701, USA}
\date{December 29, 2026}

\begin{abstract}
Altermagnets have no net magnetization in the absence of spin-orbit coupling, yet their electronic bands are split by spin. We show with a symmetry analysis and density functional calculations that the mineral cubanite, \cfs, which consists of abundant elements and is antiferromagnetic at room temperature, is a candidate $d$-wave altermagnet with a band gap. Its Fe atoms form pairs with parallel spins. The up and down pairs are related by a mirror plane and by a glide plane, but not by an inversion or a translation. The splitting is therefore odd in $k_a$ and in $k_b$ and vanishes on the planes $k_a=0$ and $k_b=0$ and on the zone faces normal to $a$ and $b$. One published band path lies entirely on these planes, which explains why its bands were described as spin-degenerate. Along our band path, the splitting reaches 190~meV within 1~eV of the band edges in the measured structure with PBE+$U$. This largest value varies between 128 and 249~meV with the Hubbard $U$; at the $\mathbf{k}$ point where it is 190~meV, the HSE06 hybrid functional gives 165~meV. With $U=6$~eV on Fe and 8~eV on Cu, but not with HSE06 at the same atomic positions, two distorted structures of nearly equal energy lie below the undistorted one; without spin-orbit coupling they keep the splitting and its nodal planes. In the measured structure, spin-orbit coupling, calculated with LDA+$U$, changes the largest splitting by less than 10~meV and lifts the degeneracy on the nodal planes through \G, where the spin component along the N\'eel vector still vanishes. The spins prefer the $a$ axis, and a weak net moment appears along $b$, as found by neutron diffraction, although its calculated size is too large.
\end{abstract}
\maketitle

\section{Introduction}
In a collinear antiferromagnet the two spin sublattices compensate each other, and the electronic bands are usually expected to be spin-degenerate. This expectation holds when the sublattices are related by a translation or by an inversion center. When they are related only by a rotation or a mirror, the bands split by spin even without spin-orbit coupling, and the splitting changes sign across the Brillouin zone~\cite{naka2019,hayami2019,yuan2020,mejkal2022,mejkal2022b}. Such compounds are now called altermagnets. The splitting has been observed by photoemission in MnTe~\cite{krempask2024,lee2024} and CrSb~\cite{reimers2024}. Symmetry classifications~\cite{cheong2025,schiff2025} and chemical design rules~\cite{fender2025} guide the search for candidates, and high-throughput searches~\cite{guo2023,gao2025,wan2025,sufyan2026,chen2026,chen2026d} have produced long lists of them.

Useful candidates should be ordered at room temperature, consist of abundant elements, and, for optical studies below the gap, be semiconducting or insulating. Hematite, a $g$-wave altermagnet, is a well-studied example~\cite{galindezruales2025,pan2026,yoshimochi2026}. Hexagonal FeS, also an altermagnet candidate, shows a spontaneous Hall effect at room temperature~\cite{takagi2025,yao2026}. Among copper-iron sulfides, chalcopyrite CuFeS$_2$ has spin-polarized bands~\cite{brekke2022} and has been identified as an altermagnetic semiconductor~\cite{malyshev2025} of $g$-wave type~\cite{xiao2026}. Its neighbor in the Cu--Fe--S system, cubanite \cfs, has, to our knowledge, not been discussed in this context.

Cubanite is a rather rare mineral~\cite{pankrushina2023} composed of abundant elements. It is orthorhombic, with space group \pcmn{} (a setting of $Pnma$)~\cite{buerger1947,szymaski1974,mccammon1992}. All metal atoms sit in sulfur tetrahedra, and the Fe tetrahedra share edges to form Fe pairs with an Fe--Fe distance of only 2.80~\AA. Single-crystal neutron diffraction at room temperature found parallel spins within each pair, antiparallel spins between neighboring pairs, 3.2~\mub{} per Fe, spins along $a$, and a weak net moment along $b$~\cite{wintenberger1974}. The weak ferromagnetism is also seen in magnetization measurements~\cite{sawada1962,townsend1973}. The order of cubanite persists until the mineral transforms irreversibly, near 270~$^\circ$C, into a cubic phase in which Cu and Fe are disordered~\cite{imbert1967,sawada1962,greenwood1968}. Orthoferrites such as LuFeO$_3$ have the same magnetic group as cubanite and are insulating $d$-wave altermagnets~\cite{mejkal2022b,yang2026c,galindezruales2025b}, many of them also ordered above room temperature~\cite{wan2025}.

Two recent studies report first-principles bands of antiferromagnetic cubanite. Pankrushina \textit{et al.}~\cite{pankrushina2022} explained the parallel alignment within the pairs by orbital-selective behavior: some electrons occupy molecular orbitals of the pair and others remain localized. Their GGA+$U$ band plot shows bands that separate along two segments of the path; the spin channels were not labeled, and the separation was not discussed. A later study of the magnetic, vibrational, and thermodynamic properties~\cite{pankrushina2026} described the electronic states as spin-degenerate along its path. It also found that \pcmn{} is dynamically unstable and favored the polar space group \pna.

Here we use symmetry to show where the bands of cubanite must be degenerate and where they can split, and we calculate the splitting. We then test whether the result depends on the crystal structure, on the functional, and on the Hubbard $U$. Finally, we include spin-orbit coupling, which could in principle blur the splitting. The identification of cubanite as an altermagnet candidate builds on the magnetic structure of 1974~\cite{wintenberger1974} and on earlier theoretical studies with the same magnetic order~\cite{pankrushina2022,pankrushina2023,pankrushina2026}.

\section{Computational methods}\label{sec:methods}
Calculations were performed with \textsc{Quantum ESPRESSO} 7.2 and 7.5~\cite{giannozzi2009,giannozzi2017,giannozzi2020}. The 24-atom crystallographic cell (4 Cu, 8 Fe, 12 S) also holds the magnetic order. Unless stated otherwise, we used the PBE functional~\cite{perdew1996} with an effective Hubbard correction~\cite{dudarev1998}. Following Ref.~\cite{pankrushina2022}, we took $U=6$~eV for Fe, $U=8$~eV for Cu, and $J=0.95$~eV, that is, $U-J=5.05$ and 7.05~eV; that work used $U$ and $J$ separately. We call this choice 6/8. The projectors are orthogonalized atomic orbitals. Since a value of $U$ is not strictly transferable between codes and projectors, we also calculated it by linear response~\cite{cococcioni2005,timrov2018,timrov2021,timrov2022} for our projectors, starting from the 6/8 ground state. For Fe the result is 5.12~eV, close to the 5.05~eV used. For Cu it is 17.9~eV, which is not usable because the $d$ shell is nearly full~\cite{yu2014,timrov2022} (Table~S2 in the Supplemental Material~\cite{SM}). In Sec.~\ref{sec:method} we vary $U$ on both elements. Pseudopotentials came from the SSSP efficiency library, version 1.3~\cite{prandini2018,dalcorso2014,kucukbenli2014,garrity2014}. The cutoffs were 90~Ry for the wave functions and 1080~Ry for the density, the $k$ mesh was $6\times4\times6$, and a Gaussian smearing of 0.002~Ry was applied. Raising the cutoff to 120~Ry or the mesh to $8\times6\times8$ changed the largest splitting on each segment by at most 0.05~meV for this setting (Table~S1).

We used the measured structure at ambient pressure~\cite{mccammon1992}, with $a=6.46$, $b=11.10$, and $c=6.22$~\AA{} in the \pcmn{} setting. These axes are kept for all structures; the polar axis of \pna{} is then $b$. Relaxations used a $4\times2\times4$ mesh and were stopped when all forces were below $4\times10^{-4}$~Ry/bohr and, for variable cells, when the pressure was below 0.5~kbar. Phonons at \G{} were obtained with \textsc{Phonopy}~\cite{togo2023,togo2023b} from finite displacements of 0.015~\AA.

The splitting is reported as the largest energy difference between the up and down bands of the same index, for energies within 1~eV of the band edges on the path. We followed the segments $X$--$Y$, $T$--$X$, \G--$S$, and $Z$--$R$, where a splitting is allowed, and \G--$X$, $Y$--\G, and \G--$Z$, where it is forbidden. The latter are the control segments. In units of the reciprocal lattice vectors, $X=(1/2,0,0)$, $Y=(0,1/2,0)$, $Z=(0,0,1/2)$, $S=X+Y$, $T=Y+Z$, and $R=X+Y+Z$. Because the largest value can jump from one band to another, we also give the mean splitting of all valence bands on the allowed segments, down to 1~eV below the valence-band top.

HSE06 calculations~\cite{heyd2003,krukau2006} used norm-conserving pseudopotentials~\cite{hamann2013,vansetten2018} with cutoffs of 90 and 360~Ry, no $U$, and shifted $k$ meshes whose points all lie off the planes where the splitting vanishes. Calculations with spin-orbit coupling used LDA~\cite{Perdew_1992}+$U$ and fully relativistic norm-conserving pseudopotentials~\cite{vansetten2018} with the same cutoffs. We chose LDA here because the self-consistent cycle of PBE+$U$ stalled for noncollinear spins in this cell. LDA+$U$ gives a similar splitting (Sec.~\ref{sec:method}). Bands with spin-orbit coupling were compared with those without it by matching the states in energy and spin (Sec.~S7). Images of the structures were made with \textsc{OVITO}~\cite{stukowski2009}.

\section{Symmetry of the splitting}
\begin{figure*}[t]
\centering\includegraphics[width=\textwidth]{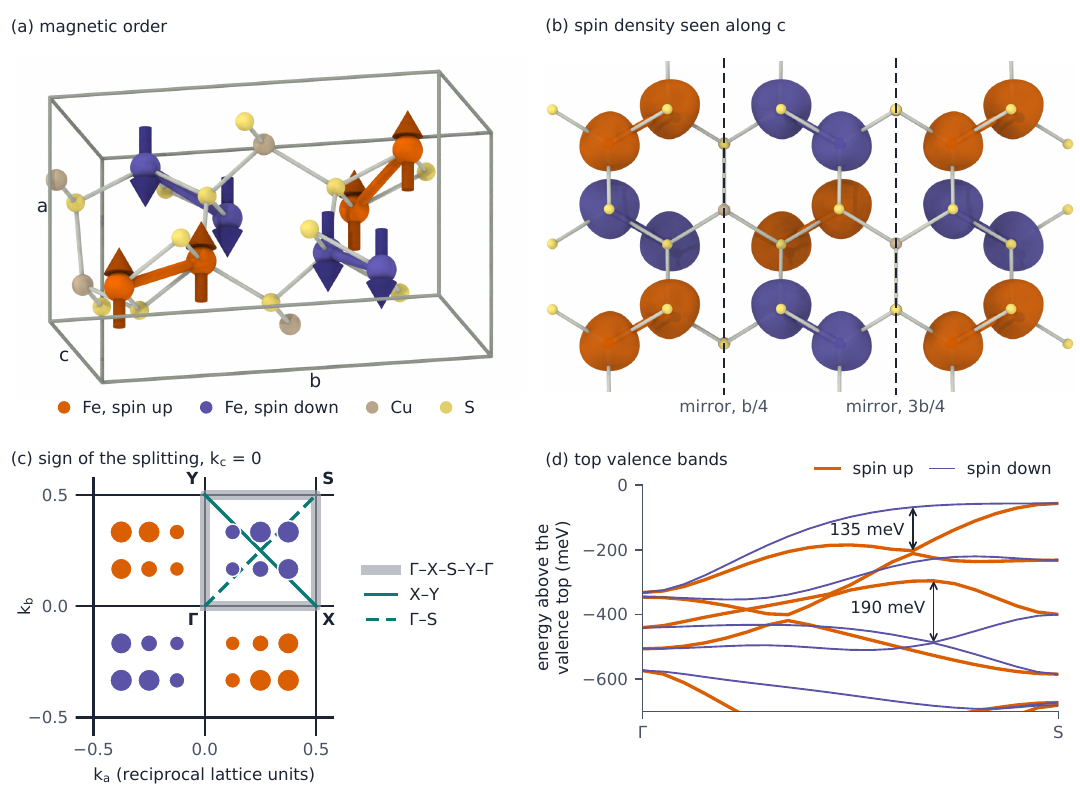}
\caption{Altermagnetism in cubanite. (a) Magnetic order in the \pcmn{} cell, with the spins along $a$; the thick bonds mark the Fe pairs. (b) Calculated spin density seen along $c$ (isosurfaces at $\pm0.02$~$e$/bohr$^3$). The mirror planes at $b/4$ and $3b/4$ exchange up and down pairs. (c) Sign and relative size of $E_\uparrow-E_\downarrow$ for the highest valence band at the points of the $8\times6\times8$ mesh with $k_c=0$ (largest dot: 103~meV). Orange: up higher; purple: down higher. The splitting vanishes on the black lines. The gray path \G--$X$--$S$--$Y$--\G{} follows them entirely, whereas $X$--$Y$ and \G--$S$ do not. (d) Highest valence bands along \G--$S$; the arrows mark the splitting of the top band and the largest splitting. All panels use the measured structure and PBE+$U$ (6/8).}
\label{fig:sym}
\end{figure*}

Figure~\ref{fig:sym}(a) shows the magnetic order. The eight Fe atoms are equivalent by symmetry and form four pairs, two up and two down. This order is the lowest in energy of six collinear orders that we compared, by 123~meV per formula unit (Table~S3). An inversion center lies in the middle of each pair, so inversion joins atoms of equal spin. The operations of \pcmn{} that join opposite spins are the mirror normal to $b$ [Fig.~\ref{fig:sym}(b)], the glide plane normal to $a$, and the twofold screw axes along $a$ and $b$. No translation or inversion joins opposite spins, because the axes of the up and down pairs have different directions. These are the conditions for altermagnetism~\cite{mejkal2022}.

\begin{figure*}[t]
\centering\includegraphics[width=\textwidth]{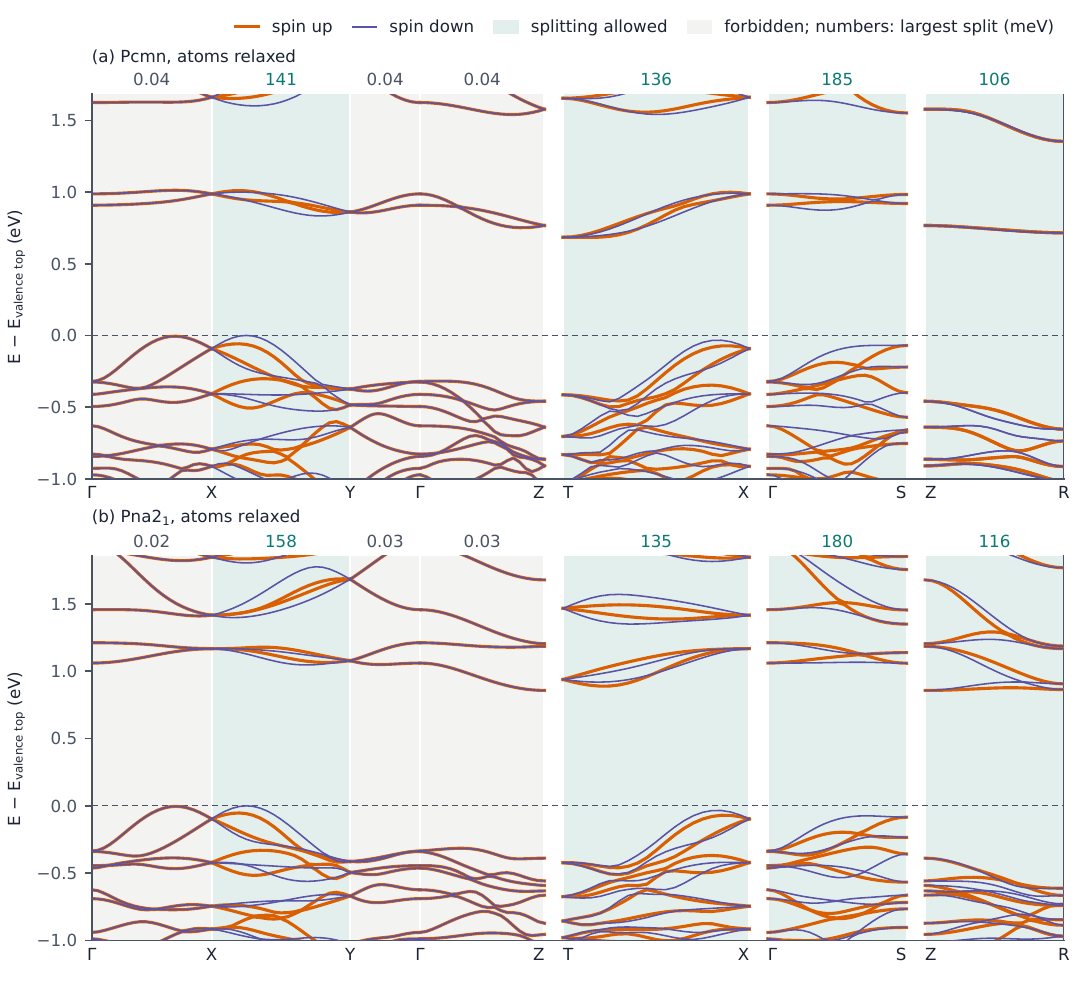}
\caption{Spin-resolved bands at the measured cell with relaxed atoms (PBE+$U$, 6/8, no spin-orbit coupling): (a) \pcmn, (b) \pna. Numbers above the panels give the largest splitting on each segment in meV. Green background: splitting allowed by symmetry; gray: forbidden.}
\label{fig:bands}
\end{figure*}

The consequences for the bands follow directly. Without spin-orbit coupling, the mirror and the glide plane give
\begin{equation}
E_\uparrow(k_a,k_b,k_c)=E_\downarrow(-k_a,k_b,k_c)=E_\downarrow(k_a,-k_b,k_c).
\label{eq:sym}
\end{equation}
The splitting is therefore odd in $k_a$ and in $k_b$, with the leading form $k_ak_b$. This is the planar $d$-wave form (spin Laue group $^2m^2m^1m$~\cite{mejkal2022}), with two nodal planes through \G. Because the bands are periodic in reciprocal space, the splitting also vanishes on the zone faces $k_a=\pm1/2$ and $k_b=\pm1/2$. The calculated signs in Fig.~\ref{fig:sym}(c) follow this rule; within a quadrant the sign depends on the band and on $k_c$. The same type of splitting is known for antiferromagnetic perovskites with this space group~\cite{rooj2025,choi2025,schiff2025,kumari2026,chen2026c}, but there the unit with parallel spins is a single ion. In cubanite it is a pair of edge-sharing tetrahedra, comparable to the molecular dimers of organic antiferromagnets~\cite{naka2019}. Such pairs of tetrahedra also occur in the chains of the candidate $d$-wave altermagnet K$_3$Fe$_2$Se$_4$, which also has space group $Pnma$, the same magnetic group, and nominal Fe$^{2.5+}$, but orders only below 110~K~\cite{gao2026,lin2026,misawa2026}.

\begin{table}[t]
\caption{Spin splitting in the measured structure with different functionals and values of $U$ on Fe/Cu (in eV; $J=0.95$~eV is subtracted from nonzero values). ``Max.'' is the largest splitting on the four allowed segments and ``Mean'' the average over the valence bands, as defined in Sec.~\ref{sec:methods}. The last two calculated rows use the points of a shifted $4\times2\times4$ mesh instead and can only be compared with each other.}
\label{tab:method}
\begin{ruledtabular}
\begin{tabular}{lccccc}
Functional & $U$ & Max. & Mean & Gap & Fe moment \\
 & & (meV) & (meV) & (eV) & (\mub) \\
\hline
PBE & none & 145 & 30 & 0.28 & 2.87 \\
PBE+$U$ & 3/0 & 128 & 26 & 0.76 & 3.19 \\
PBE+$U$ & 4.5/0 & 168 & 30 & 0.78 & 3.32 \\
PBE+$U$ & 6/0 & 193 & 26 & 0.41 & 3.40 \\
PBE+$U$ & 3/8 & 249 & 36 & 1.01 & 3.22 \\
PBE+$U$ & 4.5/8 & 178 & 33 & 1.10 & 3.35 \\
PBE+$U$ & 6/8 & 190 & 35 & 0.80 & 3.43 \\
LDA+$U$\footnotemark[1] & 6/8 & 211 & 37 & 0.94 & 3.39 \\
\hline
PBE+$U$\footnotemark[1] & 6/8 & 135 & 36 & 0.94\footnotemark[2] & 3.46 \\
HSE06\footnotemark[1] & none & 107 & 35 & 1.96\footnotemark[2] & 3.50 \\
\hline
Measured~\cite{wintenberger1974} & & & & & 3.2(2) \\
\end{tabular}
\end{ruledtabular}
\footnotetext[1]{Norm-conserving pseudopotentials.}
\footnotetext[2]{Upper limit: the mesh does not contain the band edges.}
\end{table}

The nodal planes explain the earlier band plots; standard paths often hide the splitting~\cite{sufyan2026,teng2027}. Every segment of the path in Ref.~\cite{pankrushina2026} lies on a nodal plane, so the bands had to be degenerate there. The path in Ref.~\cite{pankrushina2022} includes $T$--$X$ and $X$--$Y$, which leave the nodal planes, and the bands of its Fig.~6(a) separate on exactly these two segments. Our bands (Fig.~S1) reproduce that separation near the valence-band top and assign it to opposite spins.

\section{Spin-split bands}
In the measured structure the splitting reaches 190~meV on \G--$S$ (0.4~eV below the valence-band top), 154~meV on $X$--$Y$, 112~meV on $T$--$X$, and 82~meV on $Z$--$R$ (Table~S1). On the three control segments and on the zone faces normal to $a$ and $b$ it is at most 0.1~meV (Sec.~S1). The highest valence band alone splits by up to 135~meV [Fig.~\ref{fig:sym}(d)], and by less with HSE06 (Sec.~\ref{sec:method}), so the effect is not limited to deep states. The valence bands that split by more than 50~meV are mainly S~$3p$ with PBE+$U$ (65\%, with 15\% each of Cu~$3d$ and Fe~$3d$). With PBE+$U$ but no $U$ on Cu, they are mainly Cu~$3d$ (53\%), whereas HSE06 gives more similar shares of S~$3p$, Cu~$3d$, and Fe~$3d$ (38\%, 31\%, and 26\%; Sec.~S6). Earlier partial densities of states show mostly Cu~$3d$ and S~$3p$~\cite{pankrushina2022} or Fe~$3d$~\cite{pankrushina2026} near the valence-band top. The band gap is 0.80~eV, in agreement with the earlier GGA+$U$ value~\cite{pankrushina2022}. Figure~\ref{fig:bands} shows that the picture is the same after the atoms relax, in \pcmn{} and in \pna.

\begin{table*}[t]
\caption{Relaxed structures (PBE+$U$, 6/8; coordinates in Table~S4). $\Delta E$ is given per formula unit relative to \pna{} at the same cell condition; $d$ is the Fe--Fe distance within a pair (measured: 2.80~\AA).}
\label{tab:struct}
\begin{ruledtabular}
\begin{tabular}{lcccccl}
Structure & $\Delta E$ (meV) & $d$ (\AA) & Fe moments (\mub) & Gap (eV) & Max.\ splitting (meV) & Imaginary modes at \G{} (cm$^{-1}$) \\
\hline
\multicolumn{7}{l}{\emph{Measured cell, atoms relaxed}} \\
\pcmn & 17.4 & 2.795 & 3.46 & 0.68 & 185 & 353$i$, 326$i$, 75$i$ \\
\pna & 0 & 2.874 & 3.36, 3.53 & 0.86 & 180 & none \\
\ptt & 0.4 & 2.872 & 3.37, 3.52 & 0.85 & 211 & none \\
\hline
\multicolumn{7}{l}{\emph{Cell and atoms relaxed}} \\
\pcmn & 34.9 & 3.013 & 3.55 & 0.59 & 124 & not calculated \\
\pna & 0 & 3.147 & 3.44, 3.65 & 0.90 & 109 & not calculated \\
\end{tabular}
\end{ruledtabular}
\end{table*}

The size of the splitting is ordinary for this class of compounds. Calculated values are 100 to 200~meV in NaOsO$_3$~\cite{choi2025}, 150~meV in MnSiN$_2$~\cite{turan2026}, and up to 0.6~eV in Fe$_2$PO$_5$, a $d$-wave semiconductor that also orders above room temperature~\cite{zhang2026}. Cubanite adds a $d$-wave candidate among the copper-iron sulfides, not a record splitting.

\section{Dependence on the method}\label{sec:method}
Table~\ref{tab:method} compares the functionals. The splitting appears already in PBE without $U$, so it is not produced by the Hubbard term. We varied $U$ on Fe between 3 and 6~eV ($U-J$ from 2.05 to 5.05~eV), with and without $U$ on Cu. The splitting is present in all cases and vanishes on the control segments. Over the band-path rows of Table~\ref{tab:method} its largest value lies between 128 and 249~meV and does not follow a simple trend, because it comes from different bands. The mean is steadier, between 26 and 37~meV. The largest splitting of the highest valence band depends mainly on $U$ on Cu: 76 to 90~meV without it and 132 to 148~meV with it (Table~S1). The gap depends much more on the method: it varies between 0.28 and 1.10~eV with $U$, and on the same $k$ points HSE06 gives about twice the value of PBE+$U$ (6/8). For this reason we draw no conclusion from its size. Resistivity measurements on a single crystal show semiconducting behavior~\cite{sleight1973,wintenberger1974}. HSE06 gives 165~meV at $\mathbf{k}=(0.35,0.35,0)$ on \G--$S$, where PBE+$U$ (6/8) has its largest splitting on the path, 190~meV (Table~S5). At the four independent points of the $4\times2\times4$ mesh it gives at most 107~meV, against 135~meV with PBE+$U$. HSE06 thus supports the order of magnitude independently, but in the measured structure its largest splitting is smaller by 11 to 21\% on each mesh, and the average splitting of the highest valence band by about half (29 against 54~meV; Sec.~S6).

\section{Three candidate crystal structures}\label{sec:struct}
We confirm the finding of Ref.~\cite{pankrushina2026} that \pcmn{} is unstable in PBE+$U$ with a large $U$ on Fe. At the measured cell it has three imaginary modes at \G{} (Table~\ref{tab:struct} and Sec.~S5). The strongest is polar along $b$ and leads to \pna. The second, almost as strong, is not polar and leads to \ptt. We did not follow the third, weak mode. After relaxation, the two structures lie 17.4 and 17.0~meV per formula unit below \pcmn. Neither has an imaginary mode at \G, so both are local minima with respect to atomic displacements within the 24-atom cell, held at its measured size. Their energies differ by only 0.4~meV, too little to decide between them. In both, the two Fe atoms of a pair become inequivalent and partly charge-ordered (Sec.~S4), whereas Ref.~\cite{pankrushina2026} found equal valences.

\begin{figure*}[t]
\centering\includegraphics[width=\textwidth]{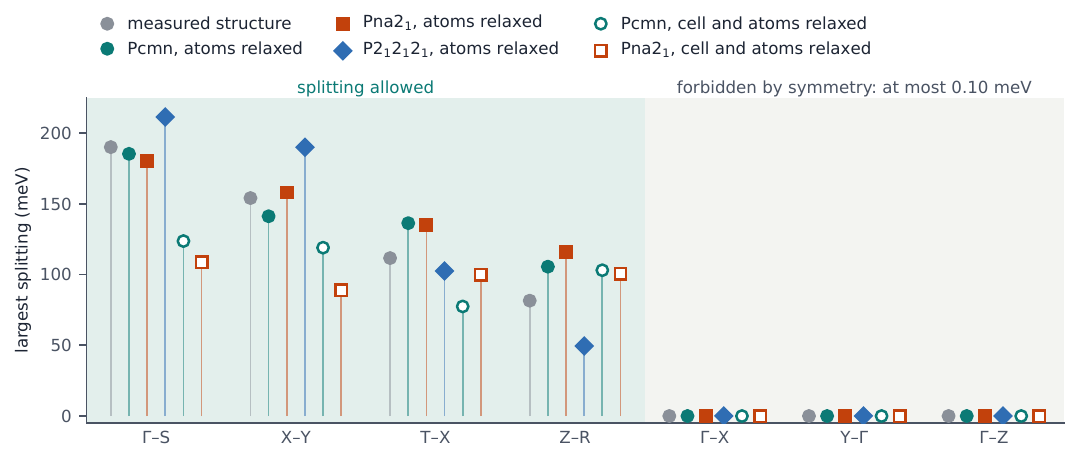}
\caption{Largest splitting on each segment for six structures (PBE+$U$, 6/8).}
\label{fig:compare}
\end{figure*}

Without spin-orbit coupling the choice of structure is not critical for the splitting. In \pna{} the glide normal to $a$ and the screw axis along $b$ still join opposite spins, and in \ptt{} the screw axes along $a$ and $b$ do. Since the bands of a collinear magnet without spin-orbit coupling are even in $\mathbf{k}$ for each spin, the nodal planes are the same in all three structures. The calculations agree (Fig.~\ref{fig:compare}): the largest splitting is 185, 180, and 211~meV at the measured cell, and at most 0.1~meV on the control segments. HSE06 also gives a splitting in all three, with 73 to 79~meV at $\mathbf{k}=(1/4,1/4,1/4)$, where PBE+$U$ gives 87 to 125~meV (Table~S5).

The energy gained by the distortion depends on the method. For the atoms relaxed with PBE+$U$ and on a common coarse $k$ mesh, \pna{} lies 15~meV per formula unit below relaxed \pcmn{} with PBE+$U$ but 34~meV above it with HSE06; for \ptt{} the values are 15 and 35~meV (Table~S5). On this mesh, adding 25\% or 50\% of the inversion-breaking part of either distortion to relaxed \pcmn{} raises the HSE06 energy by 1 or 5~meV. At the measured cell, \pna{} relaxes back to \pcmn{} in PBE+$U$ with 4.5/8 and in PBE without $U$, but stays distorted with 6/0 (Sec.~S4). Together, these results suggest that the Hubbard term exaggerates the distortion toward \pna, as found for Ca$_3$Ru$_2$O$_7$~\cite{saha2026}, although our linear-response value for Fe agrees with the larger $U$ (Sec.~\ref{sec:methods}). The atoms were not relaxed with HSE06, however, and on the coarse mesh HSE06 places relaxed \pcmn{} 14~meV above measured \pcmn, so other distortions are not excluded.

The experiments are not conclusive either. Raman spectra were interpreted in favor of \pna, because its calculated spectrum, unlike that of \pcmn, shows the measured doublet at 55 and 63~cm$^{-1}$ (calculated at 66 and 71)~\cite{pankrushina2026}. \ptt{} was not considered, and in our calculations the frequencies alone do not separate the structures (Sec.~S5). Diffraction data were refined in \pcmn~\cite{szymaski1974,mccammon1992}, although the systematic absences also allow \pna~\cite{buerger1947}. We refitted the 47 nuclear reflections listed in Ref.~\cite{wintenberger1974} with assumed errors, because the paper gives none, so the result is only indicative. With long-range order and the full calculated size, both distortions fit worse (weighted $R$ of 0.050 for \pna{} and 0.045 for \ptt) than undistorted \pcmn{} (0.028). The \pna{} distortion with a random sign in each cell fits as well as \pcmn{} (0.025; Table~S6), so local shifts of this type are not excluded. Most M\"ossbauer spectra were interpreted with a single Fe site, down to 4.2~K~\cite{imbert1967,greenwood1968,wintenberger1974}, which argues against static shifts, but one study reports two sites~\cite{nevzorov2003}. We therefore do not claim that cubanite is polar.

\begin{figure*}[t]
\centering\includegraphics[width=\textwidth]{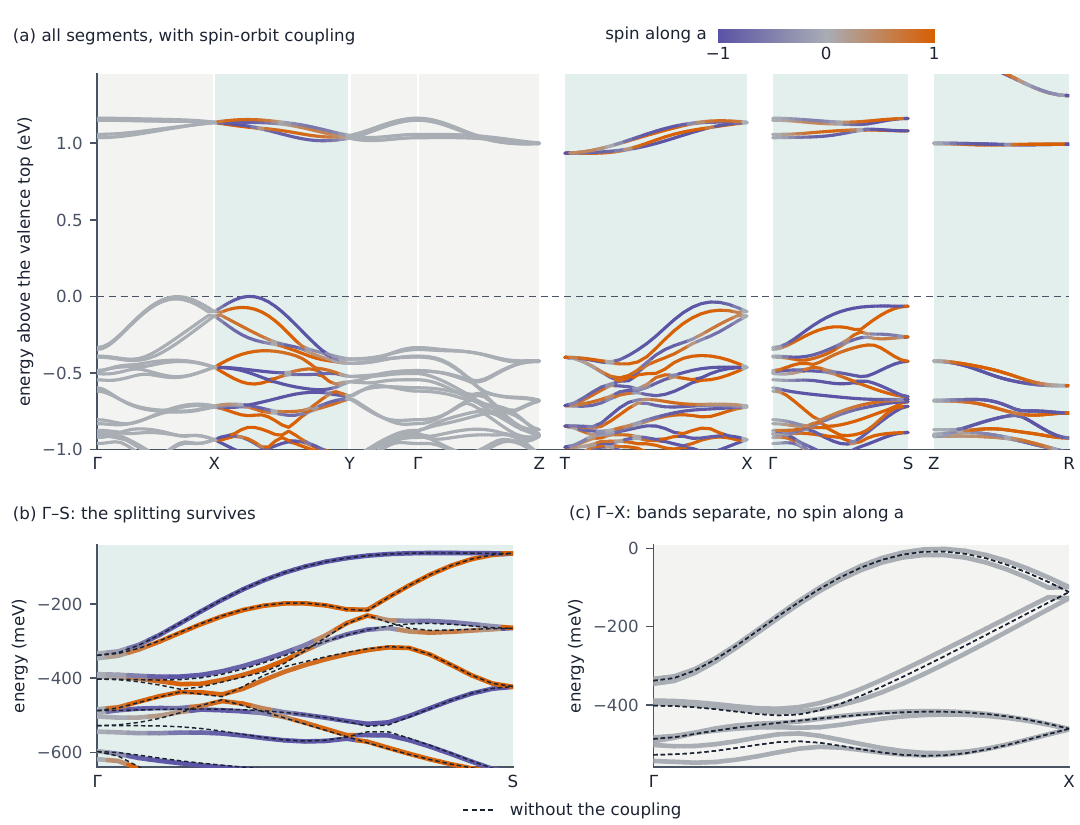}
\caption{Bands with spin-orbit coupling in the measured structure (LDA+$U$, 6/8, spins along $a$). The color gives the expectation value of the spin component along $a$, from $-1$ to 1. (a) All segments; the background colors are those of Fig.~\ref{fig:bands}. (b) \G--$S$, where the splitting is allowed. (c) \G--$X$, on a nodal plane: the bands separate by up to 48~meV, but their spin component along $a$ vanishes by symmetry. Dashed lines: the same bands without spin-orbit coupling, aligned at the valence-band top.}
\label{fig:soc}
\end{figure*}

When the cell is also relaxed, the volume grows by 11.1\% in \pcmn{} and 11.6\% in \pna{} (\ptt{} was not calculated), and the splitting falls to 124 and 109~meV. The expansion comes mainly from $U$ on Fe (Sec.~S4), and the cells of Ref.~\cite{pankrushina2026} show a similar one. We regard the values at the measured cell as the more realistic ones.

\section{Effects of spin-orbit coupling}\label{sec:soc}
\subsection{Spin direction and weak net moment}
\begin{table}[t]
\caption{Spin-orbit calculations (LDA+$U$, $U=8$~eV on Cu) for the measured structure (\pcmn) and for \pna{} with the atoms relaxed in PBE+$U$ at the measured cell. $E_b$ and $E_c$ are the energies with the spins along $b$ and $c$, relative to spins along $a$, in meV per formula unit. The net moment along $b$ for spins along $a$ is given in \mub{} per formula unit, as spin part, orbital part of the $d$ shells, and sum. The \pcmn{} values with $U=6$~eV are the same on $4\times2\times4$ and $6\times4\times6$ meshes; the other rows use $4\times2\times4$.}
\label{tab:soc}
\begin{ruledtabular}
\begin{tabular}{lccccc}
Structure, $U$ on Fe & $E_b$ & $E_c$ & Spin & Orbital & Sum \\
\hline
\pcmn, 6~eV & 2.1 & 3.7 & 0.04 & 0.108 & 0.15 \\
\pcmn, 4.5~eV & 1.4 & 2.4 & 0.02 & 0.076 & 0.10 \\
\pna, 6~eV & \pnab & \pnac & \pnaspin & \pnaorb & \pnasum \\
\hline
Experiment~\cite{delapalme1977} & & & & & 0.073(9) \\
\end{tabular}
\end{ruledtabular}
\end{table}

The spin splitting discussed so far does not need spin-orbit coupling. The coupling is needed to fix the direction of the spins and to allow a net moment~\cite{dzyaloshinsky1958,moriya1960,autieri2025,solovyev2026}. Symmetry gives the same rule in all three structures: with spins along $a$ a net moment is allowed only along $b$, with spins along $b$ only along $a$, and with spins along $c$ it is forbidden.

The calculated energies favor the $a$ axis (the direction of the N\'eel vector) in the three cases of Table~\ref{tab:soc}. In measured \pcmn{} with $U=6$~eV the spins then tilt by 0.32$^\circ$ and produce a net spin moment along $b$. Both directions agree with the neutron result~\cite{wintenberger1974}; the second follows from the first by symmetry. Section~S7 compares the magnetic group of \pna{} with that of Ref.~\cite{pankrushina2026}.

In measured \pcmn{} the calculated net moment is too large. Polarized neutrons gave $0.073\pm0.009$~\mub{} per formula unit, and the magnetization of the same crystal gave $0.063\pm0.010$~\mub~\cite{delapalme1977}. The calculated total is about 0.15~\mub, twice the neutron value. The larger part is the orbital moment of the $d$ shells (Table~\ref{tab:soc}), as was also found in calculations for MnTe~\cite{Chen_Ye_2026}. A smaller $U$ on Fe lowers the total by about one third, to 0.10~\mub, so the excess depends on the Hubbard term, whose effective form also omits the separate action of $J$ on anisotropy and canting~\cite{bousquet2010}. We therefore compare only the directions. In \pna{} with $U=6$~eV both parts are about half as large as in \pcmn, and the total is 0.07~\mub. This is close to the measured value, but, given the dependence on $U$, it is not evidence for \pna.

\subsection{Splitting with spin-orbit coupling}
Figure~\ref{fig:soc} shows the bands with spin-orbit coupling. The splitting survives: for the pairs of states that are split most, it changes from 211 to 202~meV on \G--$S$, from 148 to 142~meV on $X$--$Y$, from 123 to 128~meV on $T$--$X$, and from 106 to 102~meV on $Z$--$R$ (for other bands split by more than 50~meV it changes by up to 37~meV; Sec.~S7). The states on these segments remain strongly polarized, with a mean spin component along $a$ of 0.7 to 0.8 in absolute value.

With spins along $a$ the magnetic group of \pcmn{} is $Pc'mn'$ (BNS No.~62.448)~\cite{wintenberger1974}. Its mirror normal to $b$ reverses $k_b$ and also the spin component along $a$. The twofold screw axis along $a$, combined with time reversal, reverses $k_a$ and again the spin component along $a$. The expectation value $\langle\sigma_a\rangle$ of a nondegenerate band is therefore odd in $k_a$ and in $k_b$, just as the splitting is in Eq.~(\ref{eq:sym}), and it vanishes on the same planes. Except at $k_a=\pm1/2$ (Sec.~S7), however, the exact degeneracy on these planes is lost, as expected for altermagnets with spin-orbit coupling~\cite{fernandes2024}. On the control segments neighboring levels separate by a median of 9~meV and by at most 53~meV, while $|\langle\sigma_a\rangle|$ stays below 0.02, except where two levels are closer than 0.5~meV. A component along $b$ is allowed there and reaches 0.7. In \pcmn{} the nodal planes thus survive as planes of zero $\langle\sigma_a\rangle$ (at $k_a=\pm1/2$, where levels remain degenerate, it is the sum over each degenerate pair that vanishes). In \pna{} symmetry requires this zero only where they meet $k_c=0$ or $\pm1/2$, and in \ptt{} only on the planes normal to $a$.

\section{Implications for experiments}
One test and one possible readout follow from these results. First, for \pcmn, spin-resolved photoemission near $k_c=0$, from a single magnetic domain of an untwinned crystal and on a surface normal to $c$, should show the splitting along \G--$S$, with opposite spin components along $a$ in neighboring quadrants, and no such component along \G--$X$ and \G--$Y$ in the bulk bands. The value of $k_c$ matters because the sign of the splitting changes with it. Second, the magneto-optical Kerr effect is allowed when the magnetic group permits a net moment, and it has been used to study the insulating altermagnet hematite~\cite{pan2026,yoshimochi2026}. For cubanite, already suggested for magneto-optics~\cite{pankrushina2026}, when the spins are along $a$, a polar Kerr signal is allowed on a surface normal to $b$ but not on one normal to $a$ or $c$. Time reversal reverses both the weak moment and the sign of the splitting. A magnetic field along $b$, where 12~kOe saturates the weak moment~\cite{delapalme1977}, could therefore select one of the two altermagnetic states, with the Kerr signal as the readout, as shown for the weak moment of LaFeO$_3$ films~\cite{rieche2026}. The signal alone would not prove the splitting, because the weak moment has the same symmetry. We have not calculated the size of the signal.

\section{Conclusions}
Cubanite meets the symmetry conditions for $d$-wave altermagnetism. Its splitting is odd in $k_a$ and in $k_b$ and is hidden on most segments of the published band paths. In the measured structure it reaches 190~meV with PBE+$U$ (6/8), and HSE06 gives 165~meV at the same $\mathbf{k}$ point. It is present with all functionals and all values of $U$ tested, and in \pcmn, \pna, and \ptt. In PBE+$U$ with $U=6$~eV on Fe and 8~eV on Cu, \pcmn{} is unstable, and the other two are practically equal in energy. The available room-temperature diffraction data do not support a long-range distortion of the calculated size, HSE06 does not favor it at the PBE+$U$ atomic positions, and with a smaller $U$ on Fe \pna{} relaxes back to \pcmn. In \pcmn, spin-orbit coupling, calculated with LDA+$U$, changes the largest splitting by less than 10~meV and keeps the nodal planes for the spin component along the N\'eel vector. The preferred spin axis and the direction of the weak moment agree with neutron diffraction, whereas the size of the moment is overestimated in the measured structure. These results make cubanite a candidate altermagnet composed of abundant elements, with a band gap and with magnetic order at room temperature. Spin-resolved photoemission could test the prediction.

\begin{acknowledgments}
We thank the High Performance Computing cluster at the Universidad de Costa Rica and the Kabr\'e supercomputer at the Costa Rica National High Technology Center for computational resources and support. This research did not receive any specific grant from funding agencies in the public, commercial, or not-for-profit sectors.
\end{acknowledgments}

\section*{Data availability}
The input and output files, the structures, and the analysis scripts that support the findings of this article are openly available~\cite{rojas2026data}.

\section*{Conflict of interest}
The authors declare no competing interests.

\section*{AI Use Disclosure}
The authors used Claude Opus 5.6 (Anthropic) for assistance with drafting and correcting the text and with writing code. The authors reviewed and edited the output and take full responsibility for the content of this article.

\bibliography{references}
\end{document}


\title{Supplemental Material for ``Cubanite \cfs: An earth-abundant altermagnet candidate with magnetic order at room temperature''}
\author{Tomas Rojas\,\orcidlink{0000-0001-5745-4255}}
\affiliation{Sede de Occidente, Universidad de Costa Rica, San Ram\'on, Costa Rica}
\affiliation{Centro de Investigaci\'on en Ciencia e Ingenier\'ia de Materiales (CICIMA), Universidad de Costa Rica, San Jos\'e, Costa Rica}
\author{Ruhi Thorat\,\orcidlink{0009-0004-1597-004X}}
\affiliation{Department of Physics and Astronomy, Ohio University, Athens, Ohio 45701, USA}
\date{December 29, 2026}
\maketitle

All axes refer to the \pcmn{} setting of the main text ($a=6.46$, $b=11.10$, $c=6.22$~\AA). Values of $U$ are given as $U$ on Fe / $U$ on Cu in eV, with $J=0.95$~eV subtracted from each nonzero value. The input and output files are openly available~\cite{rojas2026data}.

\section{Settings and splitting on each segment}
\begin{figure}[h]
\centering\includegraphics[width=\textwidth]{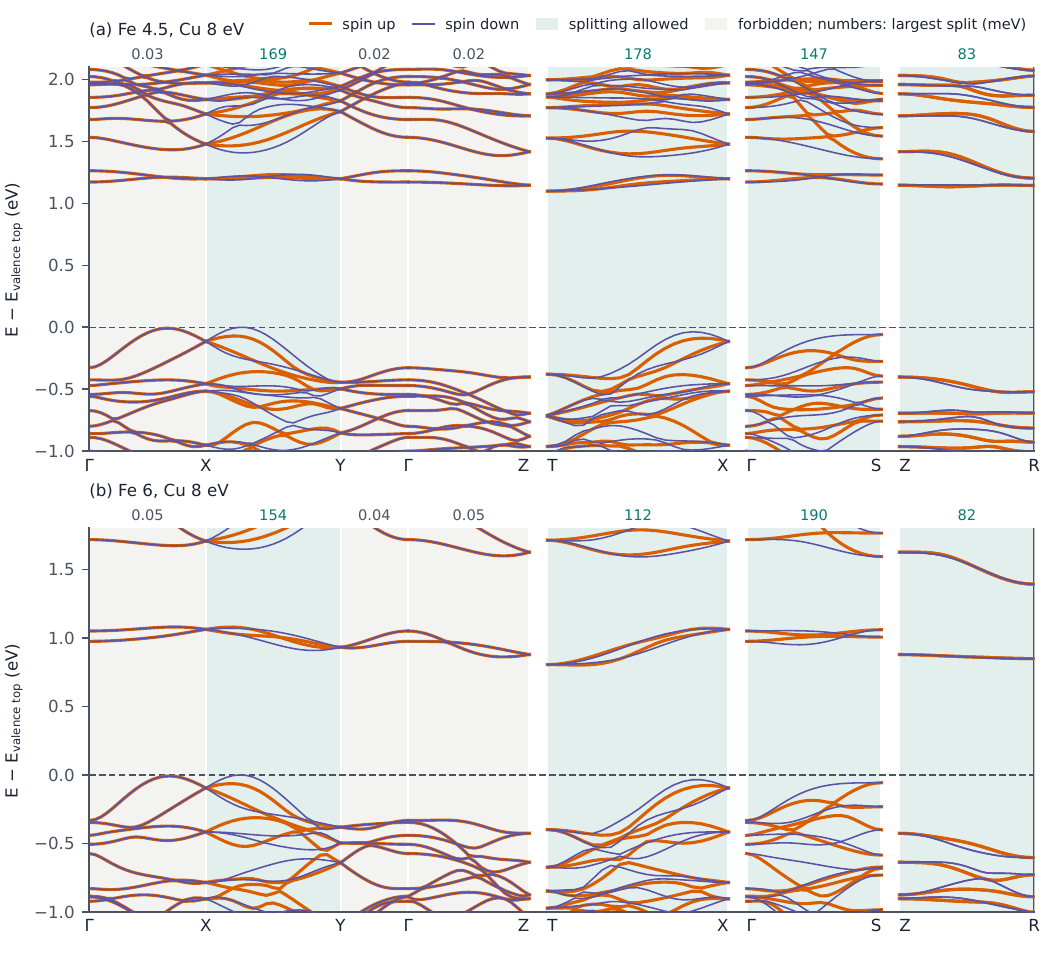}
\caption{Spin-resolved bands of the measured structure (PBE+$U$, no spin-orbit coupling) with (a) 4.5/8 and (b) 6/8. Numbers above the panels give the largest splitting on each segment in meV. Green background: splitting allowed by symmetry; gray: forbidden.}
\label{fig:measured}
\end{figure}

The runs used \textsc{Quantum ESPRESSO} 7.2 or 7.5; the same input gives the same total energy within $10^{-7}$~Ry in both. The pseudopotential files of the main setting are \texttt{Cu.paw.z\_11.ld1.psl.v1.0.0-low}, \texttt{Fe.pbe-spn-kjpaw\_psl.0.2.1}, and \texttt{s\_pbe\_v1.4.uspp.F}, with 11, 16, and 6 valence electrons. The norm-conserving sets are PseudoDojo nc-sr-04 (PBE sets for HSE06 and the comparisons in Table~\ref{tab:hse}, LDA sets for LDA+$U$) and nc-fr-04 (LDA sets, for spin-orbit coupling), standard accuracy, with 19, 16, and 6 electrons. With the norm-conserving PBE set, raising the cutoffs from 90 and 360~Ry to 120 and 480~Ry changed the splitting by at most 0.1~meV and the energy differences between measured \pcmn, relaxed \pcmn, and \pna{} by at most 0.05~meV per formula unit (PBE+$U$, 6/8, $2\times2\times2$ mesh). The LDA sets were not tested. Each segment of the band path has 21 $k$ points. Figure~\ref{fig:measured} shows the bands of the measured structure. The $k$ points of Fig.~6(a) in Ref.~\cite{pankrushina2022} refer to the same axes, as the lengths of its segments show, although the text of that paper gives the cell in the $Pnma$ setting.

In \pcmn{} the two Fe atoms of a pair are related by inversion and are therefore equivalent in the calculation. In the displaced cells used for the phonons, which do not have this symmetry, the largest minority-spin occupations of the Fe atoms differ by at most 0.04. At a given $k$ point no other pairing of up and down bands gives a smaller maximum than pairing by index, including where bands of equal spin cross, as they do next to the largest values on \G--$S$. The zone faces normal to $a$ and $b$ were checked at the 40 symmetry-independent points of the $8\times6\times8$ mesh that lie on them; the largest splitting there is 0.10~meV. On the whole mesh the largest splitting is 191~meV and the gap is 0.81~eV, close to the values on the path. The valence-band maximum on the path lies on $X$--$Y$, where the two spins differ by 68~meV, and the conduction-band minimum lies near $T$, where they differ by 8~meV. The sign of the splitting changes with $k_c$: for the highest valence band at $(1/4,1/3,k_c)$ it is $-100$~meV at $k_c=0$ and $+40$~meV at $k_c=1/2$. In Ref.~\cite{pankrushina2026} the $z$ axis is our $b$ axis. Its path, \G--$X$--$S$--$Y$--\G--$Z$--$U$--$R$--$T$--$Z$, therefore lies in the planes $k_b=0$ and $k_b=1/2$, except for \G--$Z$, which lies on $k_a=0$.

Table~\ref{tab:seg} lists the largest splitting on the four allowed segments for all settings and structures, within 1~eV of the band edges. ``Control'' is the largest value on the three segments where the splitting is forbidden (\G--$X$, $Y$--\G, and \G--$Z$). ``Mean'' is the average over the valence bands on the allowed segments, down to 1~eV below the valence-band top. ``Top band'' is the largest splitting of the highest valence band. The largest value of each row belongs to the valence bands, except in PBE without $U$, where the valence bands reach 134~meV, and with 3/0, where the largest splittings of the valence and conduction bands differ by less than 1~meV.

\begin{table}[h]
\caption{Splitting (meV) on each segment, and band gap along the path. The first ten rows and the LDA+$U$ row use the measured structure.}
\label{tab:seg}
\begin{tabular}{lrrrrcccc}
\hline\hline
Run & \G--$S$ & $X$--$Y$ & $T$--$X$ & $Z$--$R$ & Top band & Control & Mean & Gap (eV) \\
\hline
\multicolumn{9}{l}{\emph{Convergence, PBE+$U$, 6/8~eV}} \\
90 Ry, $6\times4\times6$ (main setting) & 190 & 154 & 112 & 82 & 135 & 0.05 & 35 & 0.80 \\
120 Ry, $6\times4\times6$ & 190 & 154 & 112 & 82 & 135 & 0.01 & 35 & 0.80 \\
90 Ry, $8\times6\times8$ & 190 & 154 & 112 & 82 & 135 & 0.05 & 35 & 0.80 \\
\hline
\multicolumn{9}{l}{\emph{$U$ on Fe / Cu (eV), PBE}} \\
none & 145 & 145 & 96 & 115 & 90 & 0.02 & 30 & 0.28 \\
3 / 0 & 125 & 128 & 111 & 79 & 83 & 0.02 & 26 & 0.76 \\
4.5 / 0 & 168 & 130 & 105 & 50 & 76 & 0.04 & 30 & 0.78 \\
6 / 0 & 193 & 161 & 117 & 52 & 78 & 0.04 & 26 & 0.41 \\
3 / 8 & 249 & 176 & 170 & 132 & 132 & 0.01 & 36 & 1.01 \\
4.5 / 8 & 147 & 169 & 178 & 83 & 147 & 0.03 & 33 & 1.10 \\
6 / 8 & 190 & 154 & 112 & 82 & 135 & 0.05 & 35 & 0.80 \\
\hline
LDA+$U$, 6 / 8 & 211 & 148 & 123 & 106 & 148 & 0.00 & 37 & 0.94 \\
\hline
\multicolumn{9}{l}{\emph{Relaxed structures, PBE+$U$, 6/8~eV}} \\
\pcmn, atoms relaxed & 185 & 141 & 136 & 106 & 135 & 0.04 & 37 & 0.68 \\
\pna, atoms relaxed & 180 & 158 & 135 & 116 & 130 & 0.03 & 34 & 0.86 \\
\ptt, atoms relaxed & 211 & 190 & 103 & 49 & 140 & 0.10 & 29 & 0.85 \\
\pcmn, cell and atoms relaxed & 124 & 119 & 77 & 103 & 71 & 0.02 & 26 & 0.59 \\
\pna, cell and atoms relaxed & 109 & 89 & 100 & 100 & 70 & 0.03 & 23 & 0.90 \\
\hline\hline
\end{tabular}

\end{table}

\section{Hubbard $U$ from linear response}
We calculated $U$ with density functional perturbation theory~\cite{timrov2018,timrov2021,timrov2022} for the measured structure in its antiferromagnetic state, starting from the PBE+$U$ (6/8) ground state. The cutoffs, pseudopotentials, and projectors were those of the main calculations. The $k$ mesh was $4\times2\times4$, the occupations were fixed, and the convergence threshold for the response was $10^{-6}$. One Cu and one Fe atom were perturbed; the other atoms are equivalent to them, with the spin reversed for half of the Fe atoms. The method gives an effective value, to be compared with $U-J$ (Table~\ref{tab:hp}).

\begin{table}[h]
\caption{Effective $U$ (eV) from linear response on two $q$ meshes, and the value used in the main calculations.}
\label{tab:hp}
\begin{tabular}{lccc}
\hline\hline
Shell & $1\times1\times1$ & $2\times1\times2$ & Used ($U-J$) \\
\hline
Fe $3d$ & 5.10 & 5.12 & 5.05 \\
Cu $3d$ & 17.8 & 17.9 & 7.05 \\
\hline\hline
\end{tabular}
\end{table}

The value for Fe hardly depends on the $q$ mesh and agrees with the one used, so the setting is consistent with itself for Fe, for the chosen $U$ on Cu. We did not test the $k$ mesh or another starting value of $U$. The value for Cu should not be used. The $3d$ shell is nearly full (9.8 electrons) and responds five to seven times less than that of Fe, so $U$ becomes the difference of two large numbers. Unstable or unphysically large values are known for closed $d$ shells~\cite{yu2014,timrov2022}. When $U$ on Fe is 4.5 or 6~eV, the choice for Cu changes the largest splitting by at most 10~meV, although single segments change by up to 73~meV. With 3~eV on Fe, it changes the largest splitting from 128 to 249~meV (Table~\ref{tab:seg}). The largest splitting of the highest valence band grows by 49 to 71~meV when $U$ on Cu is added.

\section{Magnetic orders}
Table~\ref{tab:orders} compares six collinear orders in the measured \pcmn{} structure (PBE+$U$, 6/8, $6\times4\times6$ mesh). The names A, B, C, and AF dimers follow Ref.~\cite{pankrushina2022}. Order A was kept in all relaxations; the other orders were not calculated for the relaxed structures. A Heisenberg model with the four shortest Fe--Fe distances misses these energies by up to 60~meV per formula unit, so we give no exchange constants.

\begin{table}[h]
\caption{Energy of the magnetic orders above order A, in meV per formula unit. The columns with distances (in \AA) give the alignment of Fe neighbors: parallel (P), antiparallel (A), or half of each (M). Reference~\cite{pankrushina2022} relaxed the structure.}
\label{tab:orders}
\begin{tabular}{lccccccl}
\hline\hline
Order & 2.80 & 3.62 & 3.77 & 4.02 & This work & Ref.~\cite{pankrushina2022} & Remark \\
\hline
A (observed) & P & A & A & A & 0 & 0 & \\
C & P & P & A & A & 123.4 & 98.1 & \\
AF dimers & A & M & M & M & 247.8 & 179.6 & antiparallel spins within each pair \\
Parallel & P & P & P & P & $\approx 286$ & -- & not converged, 285 to 292 in the last 20 steps \\
D & A & A & A & P & 317.5 & -- & stopped at $4\times10^{-8}$~Ry, steady within 0.1~meV \\
B & P & A & P & P & $\approx 402$ & 335.4 & not converged, 401 to 405 in the last 60 steps \\
\hline\hline
\end{tabular}
\end{table}

\section{Relaxed structures}
Table~\ref{tab:coord} gives the relaxed structures in fractional coordinates of the \pcmn{} setting. The origin is that of the \pcmn{} cell, so that the structures can be compared atom by atom.
The symmetry operations that generate the remaining atoms are
$(x,y,z)$, $(\tfrac12-x,y,\tfrac12+z)$, $(-x,\tfrac12+y,-z)$, $(\tfrac12+x,\tfrac12+y,\tfrac12-z)$ in \pna{} (setting $Pc2_1n$);
$(x,y,z)$, $(\tfrac12-x,\tfrac12-y,\tfrac12+z)$, $(-x,\tfrac12+y,-z)$, $(\tfrac12+x,-y,\tfrac12-z)$ in \ptt{};
and those of \pna{} together with the inversion through the origin in \pcmn.

At the measured cell the $4\times2\times4$ mesh of the relaxations and the $6\times4\times6$ mesh give the same energy differences between the three structures within 0.1~meV per formula unit. The cutoff was not varied for the relaxations. Recomputed with the plane-wave basis of the final cell, the pressure of the relaxed cells was at most 1.3~kbar. In the measured structure the pressure is 76~kbar with 6/8, 65~kbar without $U$ on Cu, 54~kbar with 4.5/8, and $-18$~kbar without any $U$; the expansion therefore comes mainly from $U$ on Fe. When the \pcmn{} cell is relaxed, the volume grows by 8.0\% with 4.5/8 and shrinks by 2.7\% without any $U$; the cells of Ref.~\cite{pankrushina2026} are larger than the measured one by 8.4\% (\pcmn) and 9.0\% (\pna). The Fe moments are integrated in atomic spheres whose radius depends on the structure. The largest minority-spin occupation of a $d$ orbital is 0.75 on every Fe site in relaxed \pcmn, 0.54 and 0.91 on the two sites of a pair in \pna, and 0.55 and 0.91 in \ptt, although the total $d$ occupations of the two sites differ by only 0.09.

\begin{figure}[h]
\centering\includegraphics[width=\textwidth]{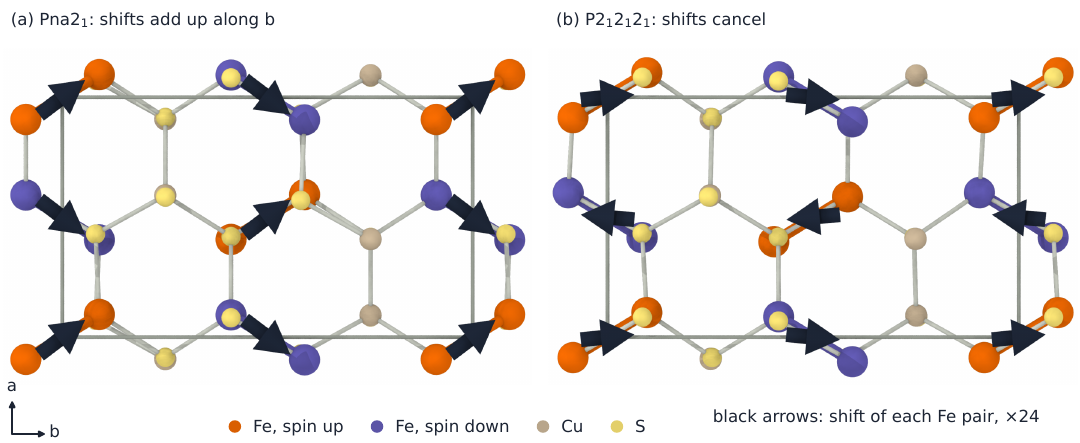}
\caption{The two distorted structures at the measured cell, seen along $c$: (a) \pna, (b) \ptt. Black arrows show the shift of each Fe pair relative to its two bridging S atoms, projected on the plane and magnified 24 times. Only the part of the relaxation that breaks the inversion symmetry of \pcmn{} is included. Each pair shifts by about the same amount in both structures; the components along $b$ add up in \pna{} and cancel in \ptt.}
\label{fig:struct}
\end{figure}

Figure~\ref{fig:struct} suggests why the two distorted structures are nearly degenerate in PBE+$U$. In both structures each Fe pair shifts relative to its two bridging S atoms by 0.075~\AA{} (\pna) or 0.077~\AA{} (\ptt), at 8$^\circ$ and 20$^\circ$ from the pair axis. The structures differ mainly in how the rows of pairs that run along $b$ are arranged: their shifts add up in \pna{} and cancel in \ptt, which suggests that the coupling between rows is weak. The two Fe atoms of a pair become inequivalent, with mean Fe--S distances of 2.27 and 2.33~\AA{} in both cases. The occupation matrices show that the electron shared by the pair, formally Fe$^{2.5+}$, becomes partly localized on the site with the longer bonds. Earlier calculations found equal valences, even without symmetry constraints~\cite{pankrushina2022} and also in \pna~\cite{pankrushina2026}. When the cell is relaxed as well, our \pna{} distortion has nearly the same pattern as that of Ref.~\cite{pankrushina2026} (normalized overlap of the displacements 0.90) but is larger (0.32 against 0.24~\AA{} for the whole cell). The two Fe sites also differ in the structure of that reference, with mean Fe--S distances of 2.32 and 2.40~\AA{} (2.32 and 2.41~\AA{} here).

The distortion toward \pna{} also depends on $U$. We relaxed \pna{} at the measured cell with 4.5/8, with 6/0, and without any $U$, starting from the 6/8 atoms, whose largest shift from \pcmn{} symmetry is 0.087~\AA. With 4.5/8 and without $U$ this shift falls below 0.01~\AA, and the energy ends within 0.1~meV per formula unit of relaxed \pcmn. With 6/0 the shift is 0.092~\AA{} after relaxation, and \pna{} lies 21.0~meV below \pcmn, against 17.4~meV with 6/8. In these tests the distortion thus requires the larger $U$ on Fe, but not $U$ on Cu. \ptt{} was not relaxed with these other values of $U$. Within \pcmn, relaxation moves the atoms by up to 0.086~\AA{} from the measured positions with 6/8, 0.099~\AA{} with 6/0, 0.056~\AA{} with 4.5/8, and 0.063~\AA{} without $U$.

\begin{table}[h]
\caption{Relaxed coordinates (PBE+$U$, 6/8), one atom of each set of equivalent atoms.}
\label{tab:coord}
\begin{tabular}{lcccc}
\hline\hline
Atom & Atoms per cell & $x$ & $y$ & $z$ \\
\hline
\multicolumn{5}{l}{\pcmn, measured cell: $a=6.460$, $b=11.100$, $c=6.220$~\AA} \\
Cu & 4 & 0.59430 & 0.25000 & 0.12497 \\
Fe & 8 & 0.40971 & 0.41289 & 0.63244 \\
S & 4 & 0.58072 & 0.25000 & 0.76226 \\
S & 8 & 0.42229 & 0.41423 & 0.25923 \\
\hline
\multicolumn{5}{l}{\pna, measured cell: $a=6.460$, $b=11.100$, $c=6.220$~\AA} \\
Cu & 4 & 0.59140 & 0.25119 & 0.12548 \\
Fe & 4 & 0.40732 & 0.41128 & 0.64121 \\
Fe & 4 & 0.59461 & 0.59027 & 0.36984 \\
S & 4 & 0.58394 & 0.25130 & 0.76309 \\
S & 4 & 0.41929 & 0.41120 & 0.27289 \\
S & 4 & 0.57049 & 0.58105 & 0.75029 \\
\hline
\multicolumn{5}{l}{\ptt, measured cell: $a=6.460$, $b=11.100$, $c=6.220$~\AA} \\
Cu & 4 & 0.59048 & 0.24919 & 0.12413 \\
Fe & 4 & 0.39762 & 0.40448 & 0.63505 \\
Fe & 4 & 0.58501 & 0.58390 & 0.36519 \\
S & 4 & 0.58464 & 0.24549 & 0.76158 \\
S & 4 & 0.41674 & 0.41507 & 0.25301 \\
S & 4 & 0.56767 & 0.58417 & 0.73181 \\
\hline
\multicolumn{5}{l}{\pcmn, relaxed cell: $a=6.670$, $b=11.515$, $c=6.451$~\AA} \\
Cu & 4 & 0.58911 & 0.25000 & 0.14382 \\
Fe & 8 & 0.41776 & 0.41196 & 0.65042 \\
S & 4 & 0.58558 & 0.25000 & 0.78132 \\
S & 8 & 0.41205 & 0.41192 & 0.28192 \\
\hline
\multicolumn{5}{l}{\pna, relaxed cell: $a=6.731$, $b=11.497$, $c=6.433$~\AA} \\
Cu & 4 & 0.58784 & 0.25093 & 0.14723 \\
Fe & 4 & 0.41279 & 0.40983 & 0.66274 \\
Fe & 4 & 0.58840 & 0.59162 & 0.34643 \\
S & 4 & 0.58839 & 0.25312 & 0.78337 \\
S & 4 & 0.40696 & 0.40850 & 0.29876 \\
S & 4 & 0.57946 & 0.58230 & 0.72636 \\
\hline\hline
\end{tabular}

\end{table}

\section{Phonons at \G}
Phonon frequencies were calculated for the 24-atom cell at the measured lattice constants, with atoms relaxed. We used \textsc{Phonopy} 4.4.0, displacements of 0.015~\AA{} with both signs, a $4\times2\times4$ $k$ mesh, and a convergence threshold of $10^{-10}$~Ry. The mesh and the cutoff were not varied. The magnetic order and the Fe moments stayed the same in every displaced cell. In \pcmn{} the three imaginary modes are at 353$i$~cm$^{-1}$ (polar along $b$, leading to \pna), 326$i$~cm$^{-1}$ (not polar, leading to \ptt), and 75$i$~cm$^{-1}$ (polar along $c$). The two strong modes involve mostly S (81 to 86\%) and Fe. In \pna{} and in \ptt{} there is no imaginary mode: the lowest optical mode is at 47 and 48~cm$^{-1}$, and the highest at 410 and 405~cm$^{-1}$, respectively. The fully symmetric modes below 80~cm$^{-1}$, the type to which Ref.~\cite{pankrushina2026} assigns the measured doublet, lie at 48 and 61~cm$^{-1}$ in \pcmn, at 47, 53, and 61~cm$^{-1}$ in \pna, and at 48, 53, 58, and 62~cm$^{-1}$ in \ptt. \pcmn{} has other Raman-active modes at 54, 62, and 71~cm$^{-1}$, so the frequencies alone do not separate the structures. Raman intensities and the LO--TO splitting were not calculated. Instabilities away from \G{} were not tested.

\section{HSE06}
The HSE06 calculations used 25\% exact exchange with a screening parameter of 0.106~bohr$^{-1}$, no $U$, and norm-conserving pseudopotentials with cutoffs of 90~Ry for the wave functions, 360~Ry for the density, and 180~Ry for the exchange operator. The exchange was sampled on a $2\times2\times2$ $q$ mesh; this mesh and the exchange cutoff were not varied. The meshes were shifted so that all $k$ points lie off the nodal planes; the $2\times2\times2$ and $4\times2\times4$ meshes then contain one and four independent points. A third mesh, $2\times2\times2$ through $(0.35,0.35,0)$, has eight independent points; on this mesh, PBE+$U$ (6/8) and HSE06 both give their largest splitting at $(0.35,0.35,0)$, 0.4~eV below the valence-band top. Table~\ref{tab:hse} compares functionals on the same mesh. Replacing the pseudopotentials of the main calculations with the norm-conserving ones changes the splitting by 2~meV. On average over the 13 points of the three meshes for the measured structure, the highest valence band splits by 54~meV with PBE+$U$ and by 29~meV with HSE06 (mesh by mesh, 77, 64, and 46~meV against 10, 30, and 31~meV); at $(0.35,0.35,0)$ the values are 107 and 74~meV. On the third mesh the average is 46~meV with 6/8, 27~meV without $U$ on Cu (6/0), and 31~meV with HSE06. This agreement of 6/0 with HSE06 holds only on average: 6/8 is closer to HSE06 at five of the eight points, and at $(0.35,0.35,0)$ no valence band within 1~eV of the valence-band top splits by more than 77~meV with 6/0 (the 160~meV in Table~\ref{tab:hse} occur at $(0.15,0.15,0)$), against 165~meV with HSE06.

The orbital character was calculated on the third mesh by projection on the orthogonalized atomic functions of the pseudopotentials, which account for 95 to 98\% of each valence state within 1~eV of the band edge. For the valence states that split by more than 50~meV the mean shares of S~$3p$, Cu~$3d$, and Fe~$3d$ are 65, 15, and 15\% with PBE+$U$ and 38, 31, and 26\% with HSE06. Without $U$ on Cu they are 30, 53, and 11\%, so the large S~$3p$ share in PBE+$U$ comes from $U$ on Cu, and neither choice gives the shares of HSE06. For the highest valence band they are 72, 12, and 13\% with PBE+$U$, 41, 47, and 8\% without $U$ on Cu, and 35, 24, and 36\% with HSE06. The lowest conduction band has 51\% (PBE+$U$) and 75\% (HSE06) of Fe~$3d$. Such shares depend on the projection method, so they can be compared only qualitatively with those of Refs.~\cite{pankrushina2022,pankrushina2026}.

\begin{table}[h]
\caption{Largest splitting on shifted meshes, within 1~eV of the band edges of each mesh. All rows use norm-conserving pseudopotentials except the one marked SSSP. Gaps are upper limits, because the meshes do not contain the band edges, and larger splittings may occur at other $k$ points. $\Delta E$ is the energy relative to measured \pcmn{} with the same functional, pseudopotentials, and mesh, in meV per formula unit; all relaxed atoms were obtained with PBE+$U$ at the measured cell. The rows with 25\% and 50\% start from relaxed \pcmn{} and add that fraction of the displacement that breaks its inversion symmetry; the shifts that keep the \pcmn{} symmetry are left out, so the rows with the full distortion are not the 100\% points of these two series. The main text gives energies relative to relaxed \pcmn, that is, differences from the rows with $-35.5$ and $+13.6$. With PBE+$U$, energy differences on the $2\times2\times2$ mesh deviate from those with the main settings by 6~meV (relaxed against measured \pcmn) and 2~meV (distorted against relaxed \pcmn).}
\label{tab:hse}
\begin{tabular}{llcccc}
\hline\hline
Structure and mesh & Functional & $\Delta E$ & Splitting (meV) & Gap (eV) & Fe moment (\mub) \\
\hline
\pcmn{} measured, $2\times2\times2$ & PBE & 0 & 82 & 0.57 & 2.96 \\
 & PBE+$U$, 6/8 & 0 & 107 & 1.19 & 3.46 \\
 & PBE+$U$, 6/8, SSSP files & 0 & 109 & 1.14 & 3.43 \\
 & HSE06 & 0 & 95 & 2.30 & 3.50 \\
\pcmn{} measured, $4\times2\times4$ & PBE+$U$, 6/8 & 0 & 135 & 0.94 & 3.46 \\
 & HSE06 & 0 & 107 & 1.96 & 3.50 \\
\pcmn{} measured, third mesh & PBE+$U$, 6/8 & 0 & 190 & 0.87 & 3.46 \\
 & PBE+$U$, 6/0 & 0 & 160 & 0.42 & 3.43 \\
 & HSE06 & 0 & 165 & 1.90 & 3.50 \\
\pcmn{} atoms relaxed, $2\times2\times2$ & PBE+$U$, 6/8 & $-35.5$ & 125 & 1.09 & 3.48 \\
 & HSE06 & $+13.6$ & 77 & 2.23 & 3.53 \\
25\% toward \pna, $2\times2\times2$ & PBE+$U$, 6/8 & $-39.1$ & 124 & 1.13 & 3.44, 3.52 \\
 & HSE06 & $+15.0$ & 77 & 2.23 & 3.51, 3.54 \\
50\% toward \pna, $2\times2\times2$ & PBE+$U$, 6/8 & $-43.8$ & 115 & 1.18 & 3.42, 3.54 \\
 & HSE06 & $+18.5$ & 77 & 2.23 & 3.49, 3.55 \\
\pna{} atoms relaxed, $2\times2\times2$ & PBE+$U$, 6/8 & $-50.8$ & \pbeupna & 1.30 & 3.39, 3.56 \\
 & HSE06 & $+47.4$ & \hsepna & 2.22 & 3.45, 3.57 \\
25\% toward \ptt, $2\times2\times2$ & PBE+$U$, 6/8 & $-39.4$ & 117 & 1.11 & 3.44, 3.52 \\
 & HSE06 & $+15.0$ & 76 & 2.23 & 3.51, 3.54 \\
50\% toward \ptt, $2\times2\times2$ & PBE+$U$, 6/8 & $-44.1$ & 108 & 1.15 & 3.42, 3.53 \\
 & HSE06 & $+18.9$ & 76 & 2.24 & 3.50, 3.55 \\
\ptt{} atoms relaxed, $2\times2\times2$ & PBE+$U$, 6/8 & $-50.9$ & 87 & 1.26 & 3.39, 3.55 \\
 & HSE06 & $+48.3$ & 73 & 2.23 & 3.45, 3.57 \\
\hline\hline
\end{tabular}
\end{table}

\section{Spin-orbit coupling}
Calculations with spin-orbit coupling used LDA+$U$, with the values of $U$ chosen for PBE and always 8~eV on Cu, and fully relativistic norm-conserving pseudopotentials with cutoffs of 90 and 360~Ry. The spins were started along $a$, $b$, or $c$ and could rotate within the symmetry that the code found at the start. For spins along $a$ or $b$ this symmetry lets these two components mix and allows no net moment along $c$; the net moment stayed along the direction allowed by the full magnetic group. For spins along $c$ it allows no net moment normal to $c$. In measured \pcmn{} with $U=6/8$, the runs with spins along $c$, and on the $4\times2\times4$ mesh also that along $b$, were stopped before they reached $10^{-10}$~Ry, when the energy was steady within 0.03~meV per formula unit. The other runs converged to $10^{-10}$~Ry; those with $U=4.5/8$ and those for \pna{} used the $4\times2\times4$ mesh. The spin moments were integrated over the cell. The orbital moments are $L_i=\mathrm{Tr}(n\hat L_i)$, with $n$ the occupation matrix of the $d$ shell in the orthogonalized atomic basis, summed over both spins and over Cu and Fe. They leave out the other shells and the region between the atoms. Cu carries about 1\% of the $d$-shell moment and less than 0.001~\mub{} of spin moment along $b$ per atom, together below the polarized-neutron limit of 0.005~\mub{} per Cu atom~\cite{delapalme1977}. In \pna{} the two Fe atoms of a pair tilt toward $b$ by 0.38$^\circ$ and 0.08$^\circ$ to opposite sides, so their spin contributions partly cancel. With spins along $a$ the magnetic group of \pna{} is $Pn'a'2_1$ ($Pc'2_1n'$ for the axes used here). The noncollinear calculation of Ref.~\cite{pankrushina2026} led to $Pn'a2_1'$ instead, which for the order considered here means spins along our $b$. In our calculation this direction lies only \pnab~meV per formula unit higher. Values of the net moment near 0.04~\mub{} per formula unit come from powders~\cite{sawada1962,townsend1973} and were measured before Ref.~\cite{delapalme1977}, which considers them less accurate.

For the bands, each state with spin-orbit coupling was assigned to a state without it at the same $k$ point by minimizing the sum over all states of $(\delta/20~\mathrm{meV})^2+\lambda(1\mp\langle\sigma_a\rangle)$, where $\delta$ is the energy difference between the two states, each counted from its own valence-band top, $\lambda$ is a weight, and the upper sign holds for up bands. The values quoted are the same for $\lambda=1$ and 4. The splitting with spin-orbit coupling is the energy difference between the partners of an up and a down band of the same index. On the $6\times4\times6$ mesh all levels at $k_a=\pm1/2$ remain at least twofold degenerate, within 0.1~meV. On the nodal planes at $k_c=\pm1/2$, and on the lines $(0,1/2,k_c)$ and $(1/2,0,k_c)$, the levels are fourfold degenerate without the coupling and split into pairs with it, except at $T$ and $R$. For the 241 pairs split by more than 50~meV without the coupling, the change is 2.9~meV in the median, more than 10~meV for 15\% of the pairs, and at most 37~meV.

\section{Refit of the neutron data}
Reference~\cite{wintenberger1974} lists 47 nuclear reflections measured at room temperature. We computed their intensities, with the scattering lengths of that paper, for the \pcmn{} structure and for structures displaced along the calculated distortions, with a scale factor, isotropic displacement parameters, and the undistorted coordinates as free parameters (15 in total). The paper gives no errors for the reflections. We assumed $\sigma^2=(0.025\,I_\mathrm{obs})^2+0.06^2$ in the units of the paper. The weighted $R$ is $[\sum(I_\mathrm{calc}-I_\mathrm{obs})^2/\sigma^2]^{1/2}/[\sum I_\mathrm{obs}^2/\sigma^2]^{1/2}$, with $I=|F|^2$. For a distortion with random sign in each cell, $F$ is the average of the structure factors for the two signs. For all three choices in Table~\ref{tab:neutron} the ordered distortions fit worse than undistorted \pcmn, but with the largest minimum error the difference is small for \pna. In the fits with ordered \pna{} the displacement parameter of the S atoms off the mirror plane reaches the lower bound that we set (0.2~\AA$^2$), and that of the other S atoms rises to 2.3 to 2.6~\AA$^2$; in the other fits all values lie between 0.5 and 1.5~\AA$^2$. For \pna{} the origin along $b$ was chosen so that the center of mass does not move. With long-range order the \ptt{} structure would also produce $hk0$ reflections with $h+k$ odd, which Ref.~\cite{wintenberger1974} reports as absent. The 290 reflection would have an intensity of 5 in the units of that paper, where the weakest listed reflection has 0.30; the paper gives no detection limit for these reflections.

\begin{table}[h]
\caption{Weighted $R$ of the refit for three choices of the relative and minimum error.}
\label{tab:neutron}
\begin{tabular}{lccc}
\hline\hline
Model & 2.5\%, 0.06 & 5\%, 0.06 & 2.5\%, 0.30 \\
\hline
Undistorted \pcmn & 0.028 & 0.029 & 0.026 \\
\pna, full calculated distortion, ordered & 0.050 & 0.054 & 0.032 \\
Same distortion with random sign in each cell & 0.025 & 0.027 & 0.023 \\
\ptt, full calculated distortion, ordered & 0.045 & 0.047 & 0.041 \\
Same distortion with random sign in each cell & 0.046 & 0.047 & 0.042 \\
\hline\hline
\end{tabular}
\end{table}

\bibliography{references}